\documentclass[letterpaper]{article} 
\usepackage{aaai2027} 
\usepackage[hyphens]{url} 
\usepackage{graphicx} 
\usepackage{natbib} 
\usepackage{caption} 
\usepackage{amsmath}
\usepackage{amssymb}
\usepackage{booktabs}
\usepackage{makecell}
\usepackage{multirow}

\title{CodeSpec: Interpretable Spectrum-to-Molecular-Graph Translation\\via Dual Codebooks}
\author{Yixin Song\textsuperscript{1}, Xiran He\textsuperscript{2},
Linjiang Chen\textsuperscript{3}, Jun Jiang\textsuperscript{3},
Chao Wang\textsuperscript{1}\corresponding}
\affiliations{
\textsuperscript{1}School of Artificial Intelligence and Data Science, University of Science and Technology of China\\
\textsuperscript{2}School of Computer Science and Technology, University of Science and Technology of China\\
\textsuperscript{3}State Key Laboratory of Precision and Intelligent Chemistry,
School of Chemistry and Materials Science, University of Science and Technology of China\\
yixinsong@mail.ustc.edu.cn, hxr2510@mail.ustc.edu.cn,\\
linjiangchen@ustc.edu.cn, jiangj1@ustc.edu.cn, wangchaoai@ustc.edu.cn
}

\begin{document}

\maketitle

\begin{abstract}
Structure elucidation from vibrational spectra is a fundamental inverse problem in chemistry, requiring both accurate molecular prediction and interpretable spectrum--structure associations. Existing sequence-based methods typically translate spectra into SMILES strings, whose convention-dependent syntax and limited representation of local chemical environments hinder both molecular generation and peak-to-substructure interpretation. In this paper, we propose \textbf{CodeSpec}, a discrete cross-modal translation framework for \emph{de novo} molecular structure elucidation. CodeSpec represents both modalities with learned discrete codebooks. A graph-based molecular tokenizer learns environment-aware atom-level tokens that preserve local structural context, while a spectral tokenizer discretizes continuous spectra using a \emph{Differential-Consistency Reconstruction} objective that retains diagnostic peak morphology. An encoder--decoder Transformer then translates spectral tokens into molecular tokens, generating structures atom by atom rather than SMILES symbol by symbol. Experiments on QM9S-IR, QM9S-Raman, and FG26-IR demonstrate state-of-the-art top-$k$ accuracy. Further analyses show that CodeSpec learns spectrum--substructure correspondences consistent with established spectroscopic rules and uses the associated spectral regions during molecular generation.

\end{abstract}

\begin{links}
\link{Code}{https://github.com/YixinRoll/CodeSpec}
\end{links}

\section{Introduction}
\label{sec:intro}
Vibrational spectroscopy~\cite{muro2015vibrational} --- chiefly infrared (IR) absorption and Raman scattering --- is one of the most accessible and information-rich probes of molecular structure available to chemists~\cite{adhikary2017transparent}. Each spectrum encodes the normal modes of a molecule, and characteristic absorption peaks have long served as fingerprints of specific functional groups, ring systems, and bonding environments~\cite{jablonka2022making}. 
Consequently, recovering a molecular structure from its vibrational spectrum is a fundamental inverse problem with broad applications in synthetic chemistry, natural-product discovery, environmental monitoring, and forensic analysis~\cite{becucci2016high,devata2024deepspinn,renner2019data,tinetti2013spectroscopy,sun2009infrared}.
Despite decades of expert-curated rules and spectral libraries, structure elucidation remains labor-intensive and difficult to scale. Deep learning enables automated spectrum-to-structure prediction, but black-box predictive models are insufficient for practical use~\citep{wang2021personalized,liu2026rethinking}. For chemists, interpretable links between characteristic peaks and chemical substructures are important for assessing predicted structures, distinguishing among plausible candidates, and connecting AI outputs to established spectroscopic reasoning.

Recent deep-learning-based approaches to spectrum-to-structure prediction can be broadly grouped into two camps. The first generates molecules in 2D~\cite{bohde2025diffms,harnik2026aligning,sun2026novo,nie2026flowms} or 3D~\cite{hoogeboom2022equivariant,xu2023geometric,wang2025diffspectra,xiong2025atomic} space, typically via diffusion models. While spatially expressive in capturing the intrinsic topological and geometric prior of molecules, these methods are computationally expensive and often rely on the chemical formula. The second, and currently dominant, line of work treats the problem as a sequence-to-sequence translation from the spectrum to a linearized string representation of the molecule~\cite{ibm_alberts2024leveraging, pbsa_wu2025transformer, ir2mol_alberts2025setting}, with SMILES (Simplified Molecular Input Line Entry System)~\cite{weininger1988smiles} being most commonly used and demonstrating empirical superiority~\cite{ibm_alberts2024leveraging}.

While SMILES encodes molecular connectivity through a well-established grammar, it is not an ideal translation target for spectrum-to-structure elucidation. First, its convention-dependent linearization allows the same molecular graph to be represented by different strings~\cite{weininger1988smiles,jp2026molecularrepresentationsaichemistry}, forcing the model to learn notation-specific syntax in addition to chemical regularities. Second, individual SMILES symbols do not explicitly represent interatomic relations or local chemical environments~\cite{jiang2022multigran}. This representation mismatch not only weakens the modeling of molecular topology during symbol-by-symbol generation, but also makes it difficult to associate spectral peaks with chemically meaningful substructures. The latter is particularly important for vibrational spectroscopy, where peak positions and profiles are determined by functional groups within their local chemical environments~\cite{coates2000interpretation}.

A natural alternative is to translate spectra directly into discrete molecular units that encode local chemical environments. Realizing this paradigm, however, requires addressing two modality-specific challenges~\citep{zhang2025hierarchical}. On the molecular side, a finite vocabulary must distinguish diverse local atomic environments while preserving sufficient structural information for graph reconstruction. On the spectral side, continuous vibrational signals must be discretized without smoothing, shifting, or merging the local peak profiles that carry diagnostic chemical information.

To address these challenges, in this paper, we propose \textbf{CodeSpec}, a discrete cross-modal translation framework for \emph{de novo} molecular structure elucidation from vibrational spectra. Rather than translating spectra into artificial 1D strings, CodeSpec operates on two modality-specific discrete codebooks. First, a graph-based molecular tokenizer learns an environment-aware atom-level codebook, where each token corresponds to atoms sharing highly similar chemical contexts, such as neighboring functional groups. Concurrently, a spectral tokenizer compresses continuous vibrational signals into a discrete spectral codebook, serving as an information bottleneck while using a \emph{Differential-Consistency Reconstruction} objective to preserve both absolute intensities and local peak morphology. Cross-modal generation is then formulated as a translation from spectral tokens to molecular tokens using an encoder--decoder Transformer, enabling the model to generate molecules atom by atom rather than symbol by symbol. Experiments on QM9S-IR, QM9S-Raman, and FG26-IR demonstrate that CodeSpec consistently outperforms representative Transformer- and diffusion-based baselines. Moreover, interpretability studies reveal chemically meaningful correspondences between local molecular environments and spectral regions and show how the translator uses these correspondences to ground molecule generation in specific regions of the spectrum.
Our contributions are summarized as follows:
\begin{itemize}
\item We formulate molecular structure elucidation as discrete translation from spectral tokens to molecular graph tokens, avoiding SMILES-specific syntax.
\item We develop dual codebooks for environment-aware atomic structures and peak-preserving spectral patterns, enabled by Differential-Consistency Reconstruction.
\item CodeSpec achieves state-of-the-art top-$k$ accuracy on QM9S and FG26, while revealing chemically meaningful spectrum--substructure correspondences.

\end{itemize}

\section{Related Work}
\label{sec:related}

\subsection{Structure Elucidation from Vibrational Spectra}
\label{sec:rel-inverse}

Recent work often formulates structure elucidation as direct translation from a vibrational spectrum to a linearized molecular string. IBM~\cite{ibm_alberts2024leveraging} demonstrates the effectiveness of encoder--decoder Transformers for modeling spectral features and long-range structural dependencies. PBSA~\cite{pbsa_wu2025transformer} addresses coarse input sampling with fixed-size spectral patches that preserve finer-grained spectral detail. Subsequent work further develops this paradigm: IR2Mol~\cite{ir2mol_alberts2025setting} introduces architectural refinements and constrained decoding, while TranSpec~\cite{hu2025deep} improves spectral feature extraction and employs GNNs for structural validation.

A second class of methods generates molecules directly in topological or geometric space. Reinforcement-learning approaches~\cite{ellis2023deep,devata2024deepspinn} construct molecules atom-by-atom using a chemistry-aware action set, but struggle with combinatorial complexity from ring closures. Alternatively, diffusion-based models can produce 2D graphs or 3D conformers by learning to establish chemical bonds or recover 3D coordinates from a given set of atoms, naturally capturing topological or geometric priors~\cite{wang2025diffspectra}. However, given the high cost of high-quality 3D data, 2D graph models offer a tractable path for learning bonding rules and atomic connectivity~\cite{bohde2025diffms}. Despite their structural awareness, diffusion-based approaches perform iterative refinement during inference; sampling multiple candidates repeats this multi-step process and compounds inference cost~\cite{cheng2025scalable,nie2026flowms}.

\subsection{Variational and Discrete Latent Models for Molecular Generation}
\label{sec:rel-vae}
Variational autoencoders (VAEs)~\cite{pinheiro2021variational,gomez2018automatic} provide a principled framework for unsupervised representation learning. Early molecular VAEs introduce grammar- and parse-tree-based decoders to reduce syntactic collapse~\cite{kusner2017grammar,dai2018syntax}. To escape the constraints of linearized representations, GraphVAE~\cite{graphvae_simonovsky2018graphvae} and JT-VAE~\cite{jin2018junction} introduce training directly over 2D graphs, summarizing molecules as graph-level continuous embeddings~\cite{nguyen2025transformer}. This restores topological consistency but inherits the posterior collapse problem of continuous-latent VAEs. To address these issues, recent work has turned to discrete latent spaces obtained through vector quantization. VQGAE~\cite{vqgae_akhmetshin2023construction} learns a molecular VQ codebook and explores the resulting discrete latent space with a genetic algorithm in order to discover novel molecules; however, this scheme ultimately remains a heuristic search guided by an external scoring function rather than modeling molecular structures. Other graph-autoencoder variants~\cite{dgae_boget2024discrete,gvt_zheng2026graph} seek to model the structural priors.

\section{Methods}
\label{sec:methods}

\subsection{Solution Overview}

\begin{figure*}[t]
    \centering
    \includegraphics[width=\textwidth]{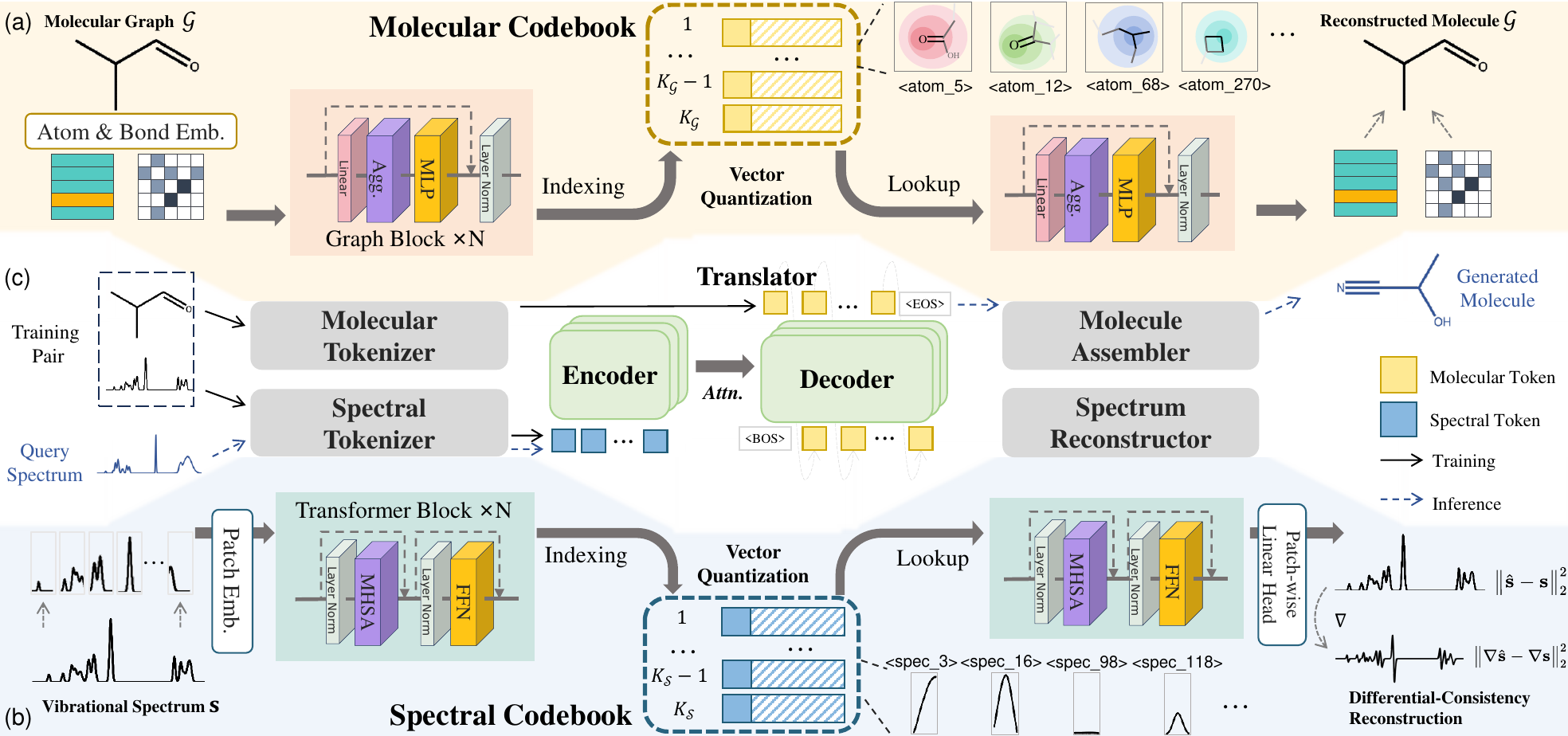}
    \caption{Overview of the CodeSpec architecture. (a) Stage 1: A molecule VQVAE tokenizes molecular graphs into $\mathbf{t}^{\mathcal{G}}$ by learning an environment-aware atom-level codebook. (b) Stage 2: Another spectrum VQVAE tokenizes patched spectra into $\mathbf{t}^{\mathcal{S}}$. (c) Stage 3: Modeling structure elucidation as a cross-codebook translation task between $\mathbf{t}^{\mathcal{S}}$ and $\mathbf{t}^{\mathcal{G}}$ with a Transformer.}
    \label{fig:framework}
\end{figure*}

We address the problem of \emph{de novo} molecular structure elucidation from vibrational spectra: given a vibrational spectrum $\mathbf{s}\in\mathbb{R}^{L}$, with $L$ uniformly sampled wavenumber points per modality, recover the underlying 2D molecular graph $\mathcal{G}=(\mathcal{V},\mathcal{E})$ with atom labels $\mathbf{a}_i$ and bond labels $\mathbf{b}_{ij}$.

CodeSpec decomposes the task into three components, illustrated in Figure~\ref{fig:framework}. The molecular tokenizer compresses each molecular graph into a sequence of discrete environment-aware atom-level tokens $\mathbf{t}^{\mathcal{G}}=(t_1^{\mathcal{G}},\dots,t_N^{\mathcal{G}})$ drawn from a molecular codebook $\mathcal{C}_{\mathcal{G}}\subset\mathbb{R}^{d_{\mathcal{G}}}$. The spectral tokenizer compresses each spectrum into a sequence of discrete patch-level tokens $\mathbf{t}^{\mathcal{S}}=(t_1^{\mathcal{S}},\dots,t_M^{\mathcal{S}})$ drawn from a spectral codebook $\mathcal{C}_{\mathcal{S}}\subset\mathbb{R}^{d_{\mathcal{S}}}$. The translator learns a conditional distribution $p_\theta(\mathbf{t}^{\mathcal{G}}\mid\mathbf{t}^{\mathcal{S}})$ and autoregressively generates a molecular token sequence with an encoder--decoder Transformer. The molecular decoder is then reused to assemble the generated tokens into a molecular graph.

\subsection{Stage 1: Molecular Graph Tokenization}
\label{subsec:stage1}
We frame molecular tokenization as a self-supervised 2D graph reconstruction task using a VQVAE. The autoencoder preserves essential topological and node features for faithful reconstruction, while the vector quantization bottleneck clusters continuous atomic embeddings into discrete tokens representing structurally similar atoms~\citep{wang2026face}. We use a GNN encoder to leverage its inductive biases (permutation invariance, locality, and message passing~\citep{liu2026revisitinggraphcollaborativefiltering}) for molecular graphs.

\paragraph{Environment-aware Graph Encoder} Let the molecule be $\mathcal{G}=(\mathcal{V},\mathcal{E})$ with $|\mathcal{V}|=N$. Atom features $\mathbf{a}_i$ and bond features $\mathbf{b}_{ij}$ are first embedded to $\mathbf{h}_i^{(0)}$ and $\mathbf{e}_{ij}$ of dimension $d$ through learned embedding tables.
The GNN encoder $\mathrm{Enc}_{\mathcal{G}}$ then stacks $L_{\text{enc}}$ graph message-passing blocks~\cite{gilmer2017neural,hamilton2017inductive}. At layer $\ell$, each atom aggregates information from its graph neighborhood $\mathcal{N}(i)=\{j\mid(i,j)\in\mathcal{E}\}$, with bond embeddings injected: 
{\small
\begin{equation}
\begin{aligned}
\mathbf{m}_{ij}^{(\ell)} &= W_m^{(\ell)}\,\mathbf{h}_j^{(\ell)} + W_e^{(\ell)}\,\mathbf{e}_{ij}, \\
\mathbf{h}_i^{(\ell+1)} &= \mathbf{h}_i^{(\ell)} + \mathrm{MLP}\!\Bigl(
\bigl[\mathbf{h}_i^{(\ell)}\,\big\|\,
|\mathcal{N}(i)|^{-1}
{\textstyle\sum_{j\in\mathcal{N}(i)}}\mathbf{m}_{ij}^{(\ell)}
\bigr]\Bigr),
\end{aligned}
\end{equation}
}%
where $[\,\cdot\,\|\,\cdot\,]$ denotes vector concatenation. The final atom representations $\mathbf{z}_i\!\equiv\!\mathbf{h}_i^{(L_{\text{enc}})}$ capture information about their local environment via message passing and aggregation.

\paragraph{Vector Quantization} We discretize the continuous atom representations via a learned codebook $\mathcal{C}_{\mathcal{G}}=\{\mathbf{c}_1,\dots,\mathbf{c}_{K_{\mathcal{G}}}\}\subset\mathbb{R}^{d}$. Each $\mathbf{z}_i$ is replaced by its nearest codeword~\cite{van2017neural}:
{\small
\begin{equation}
t_i^{\mathcal{G}} = \arg\min_{k\in\{1,\dots,K_{\mathcal{G}}\}}\,\big\|\mathbf{z}_i - \mathbf{c}_k\big\|_2^2,\qquad
\mathbf{z}_i^{q} = \mathbf{c}_{t_i^{\mathcal{G}}}.
\end{equation}
}%
Gradients flow through the quantizer via a straight-through estimator (STE)~\cite{bengio2013estimating} to facilitate backpropagation through this operation, and the standard codebook commitment loss is
{\small
\begin{equation}
\mathcal{L}_{\text{vq}}^{\mathcal{G}} = \frac{1}{N}\sum_{i=1}^{N}\Big(\big\|\mathrm{sg}[\mathbf{z}_i] - \mathbf{c}_{t_i^{\mathcal{G}}}\big\|_2^2 + \beta_{\mathcal{G}}\,\big\|\mathbf{z}_i - \mathrm{sg}[\mathbf{c}_{t_i^{\mathcal{G}}}]\big\|_2^2\Big),
\end{equation}
}%
where $\mathrm{sg}[\cdot]$ denotes the stop-gradient operator. This quantization yields a fine-grained, semantically rich codebook where each codeword represents a distinct class of atoms sharing similar local chemical environments, such as specific functional groups, branching patterns, or ring systems.

\paragraph{Molecular Graph Assembler}

The graph decoder $\mathrm{Dec}_{\mathcal{G}}$ reconstructs $\mathcal{G}$ from atom-level tokens $\mathbf{t}^{\mathcal{G}}$. Because standard message-passing GNNs are bounded by the $1$-Weisfeiler-Lehman test~\cite{morris2019weisfeiler}, they cannot distinguish some structurally equivalent atoms~\cite{you2021identity,xu2018powerful}, making faithful reconstruction of symmetric molecules ambiguous.  To overcome the inherent limit, we add learnable positional embeddings to the decoder, following prior discrete graph autoencoding approaches~\cite{dgae_boget2024discrete,vqgae_akhmetshin2023construction,gvt_zheng2026graph}.

We then apply graph blocks on the complete graph without ground-truth bond features, enforcing the decoder to recover topology from the discrete atom-level tokens. Following several layers of dense graph blocks, the decoder yields final node representations $\mathbf{r}_i$.  $\mathbf{r}_i$ is fed to two prediction heads. The atom head predicts atom types, and the bond head predicts the type of every potential edge $(i,j)$:
{\small
\begin{equation}
\begin{aligned}
\mathbf{p}^{\text{atom}}_i &= \mathrm{softmax}\!\left(W_a\,\mathbf{r}_i\right), \\
\mathbf{p}^{\text{bond}}_{ij} &= \mathrm{softmax}\!\!\left(W_b\,[\mathbf{r}_i\,\|\,\mathbf{r}_j]
+ W_b\,[\mathbf{r}_j\,\|\,\mathbf{r}_i]\right).
\end{aligned}
\end{equation}
}%
Molecular tokenization is trained with a node-level cross-entropy $\mathcal{L}_{\text{atom}}$ on atom types, a pairwise cross-entropy $\mathcal{L}_{\text{bond}}$ on bond types over all $\binom{N}{2}$ atom pairs, and the VQ term, yielding the objective
{\small
\begin{equation}
\mathcal{L}_{\mathcal{G}} = \mathcal{L}_{\text{atom}} + \mathcal{L}_{\text{bond}}+ \lambda_{\mathcal{G}}\,\mathcal{L}_{\text{vq}}^{\mathcal{G}}.
\end{equation}
}

\subsection{Stage 2: Spectrum Tokenization}
\label{subsec:stage2}

\paragraph{Patch Encoding and Quantization} 

Instead of lossy downsampling~\cite{ibm_alberts2024leveraging} or integer quantization~\cite{pbsa_wu2025transformer,ir2mol_alberts2025setting} at the input, we learn a spectral vocabulary through self-supervision while retaining the input resolution. We divide $\mathbf{s}\in\mathbb{R}^{L}$ into $M=\lceil L/P\rceil$ non-overlapping patches $\{\mathbf{P}_m\in\mathbb{R}^{P}\}_{m=1}^{M}$, zero-padding the final patch if necessary.
Each patch is linearly projected to width $d_{\mathcal{S}}$ and combined with a positional embedding $\mathbf{p}_m^{\text{pos}}$:
{\small
\begin{equation}
\mathbf{x}_{m}^{(0)} = W_p\,\mathbf{P}_{m} + \mathbf{p}_m^{\text{pos}}.
\end{equation}
}%
The patches are subsequently processed by a Transformer encoder $\mathrm{Enc}_{\mathcal{S}}$, producing $\mathbf{H}\in\mathbb{R}^{ M\times d_{\mathcal{S}}}$. The continuous patch representations are then quantized:
{\small
\begin{equation}
t_{m}^{\mathcal{S}} = \arg\min_{k\in\{1,\dots,K_{\mathcal{S}}\}}\,\big\|\mathbf{H}_{m} - \mathbf{c}_k\big\|_2^2
\end{equation}
}%
with codebook $\mathcal{C}_{\mathcal{S}}=\{\mathbf{c}_1,\dots,\mathbf{c}_{K_{\mathcal{S}}}\}$. Each spectral token therefore represents a recurring local spectral pattern. Beyond providing a discrete interface to the downstream Transformer-based translator, vector quantization acts as an information bottleneck that can map small input variations to the same code and suppress redundant fluctuations.

\paragraph{Differential-Consistency Reconstruction}

The spectral decoder $\mathrm{Dec}_{\mathcal{S}}$ mirrors the encoder's architecture, followed by a linear prediction head that reconstructs the continuous spectrum $\hat{\mathbf{s}}$ from discrete patch tokens $\mathbf{t}^{\mathcal{S}}$. The chemical information within a spectrum is primarily encoded in the \emph{positions} and \emph{shapes} of its peaks. Consequently, relying solely on a standard pointwise MSE, which sometimes yields smoothed reconstructions that merge adjacent peaks, leads to chemical semantic inconsistency. To ensure the reconstruction is faithful to not only absolute intensities but also local spectral profiles, we adopt a differential-consistency reconstruction loss:
{\small
\begin{equation}
\mathcal{L}_{\text{recon}}^{\mathcal S} = \frac{\alpha\,\big\|\hat{\mathbf{s}}-{\mathbf{s}}\big\|_2^2 + \beta\,\big\|\nabla\hat{\mathbf{s}} - \nabla{\mathbf{s}}\big\|_2^2}{\alpha+\beta}, \label{eq:diffloss}
\end{equation}
}%
where $\nabla$ denotes the first-order difference operator along the sequence dimension, and $\alpha$ and $\beta$ are balancing coefficients. 
Analogous to the molecular tokenization in Stage 1, the spectral codebook is updated via the STE and a corresponding VQ commitment loss $\mathcal{L}_{\text{vq}}^{\mathcal{S}}$. The reconstruction constraint is then combined with the codebook term to form the overall spectrum tokenization objective:
{\small
\begin{equation}
\resizebox{0.89\columnwidth}{!}{$
\begin{gathered}
\mathcal{L}_{\text{vq}}^{\mathcal{S}} = \frac{1}{M}\sum_{m=1}^{M}\Big(\big\|\mathrm{sg}[\mathbf{H}_m] - \mathbf{c}_{t_m^{\mathcal{S}}}\big\|_2^2 + \beta_{\mathcal{S}}\,\big\|\mathbf{H}_m - \mathrm{sg}[\mathbf{c}_{t_m^{\mathcal{S}}}]\big\|_2^2\Big), \\
\mathcal{L}_{\mathcal{S}} = \mathcal{L}_{\text{recon}}^{\mathcal S} + \lambda_{\mathcal{S}}\,\mathcal{L}_{\text{vq}}^{\mathcal{S}}.
\end{gathered}
$}
\end{equation}
}%

\subsection{Stage 3: Learning the Cross-Codebook Translation with a Transformer}
\label{subsec:stage3}
For Stage 3, we freeze the independently trained spectral and molecular tokenizers and use them to map their respective inputs to discrete code-index sequences. Specifically, the spectral encoder and quantization layer produce $\mathbf{t}^{\mathcal{S}} \in \{1,\dots,K_{\mathcal{S}}\}^M$, while their molecular counterparts produce $\mathbf{t}^{\mathcal{G}} \in \{1,\dots,K_{\mathcal{G}}\}^N$. Representing both modalities with discrete vocabularies allows us to formulate structure elucidation as conditional translation from $\mathbf{t}^{\mathcal{S}}$ to $\mathbf{t}^{\mathcal{G}}$. We implement this mapping with an encoder--decoder Transformer based on BART~\cite{lewis2020bart}. Its decoder generates the molecular token sequence autoregressively by factorizing
{\small
\begin{equation}
p_\theta\!\left(\mathbf{t}^{\mathcal{G}}\,\big|\,\mathbf{t}^{\mathcal{S}}\right) = \prod_{n=1}^{N+1} p_\theta\!\left(t_n^{\mathcal{G}}\,\big|\,t_{<n}^{\mathcal{G}},\,\mathbf{t}^{\mathcal{S}}\right),
\end{equation}
}%
through cross-attention to the encoder output. Specifically, the discrete spectral tokens $\mathbf{t}^{\mathcal{S}}$ are first embedded and processed via self-attention within the encoder to form the continuous memory states $\mathbf{H}^{\mathcal{S}}$. Letting $\mathbf{H}^{\mathcal{G}}_{<n}$ denote the current hidden states of the decoder, we introduce a temperature parameter $\tau > 0$ into the cross-attention:
{\small
\begin{equation}
\resizebox{0.89\columnwidth}{!}{$
\begin{gathered}
\mathbf{Q}_{<n} = \mathbf{H}^{\mathcal{G}}_{<n}\mathbf{W}_Q,\qquad
\mathbf{K} = \mathbf{H}^{\mathcal{S}}\mathbf{W}_K,\qquad
\mathbf{V} = \mathbf{H}^{\mathcal{S}}\mathbf{W}_V, \\
\text{CrossAttention}\!\left(\mathbf{H}^{\mathcal{G}}_{<n}, \mathbf{H}^{\mathcal{S}}\right)
= \text{softmax}\!\left(\frac{\mathbf{Q}_{<n}\mathbf{K}^{\top}}{\tau\sqrt{d_k}}\right)\mathbf{V}.
\end{gathered}
$}
\end{equation}
}%
where $\mathbf{W}_Q, \mathbf{W}_K, \mathbf{W}_V$ are trainable projection matrices. Because each generation step emits one atom-level token rather than one SMILES character, the translator effectively constructs molecules \emph{atom by atom} rather than \emph{symbol by symbol}, which removes the burden of learning convention-dependent linguistic syntax.
The translation objective is optimized using cross-entropy loss:
{\small
\begin{equation}
\resizebox{0.91\columnwidth}{!}{$
\mathcal{L}_{\text{trans}} = -\frac{1}{N+1}\sum_{n=1}^{N+1}\sum_{k=1}^{|\mathcal{C}_{\mathcal{G}}|} q_n[k]\,\log p_\theta\!\left(t_n^{\mathcal{G}}=k\,\big|\,t_{<n}^{\mathcal{G}},\,\mathbf{t}^{\mathcal{S}}\right),
$}
\end{equation}
}%
where $q_n$ is the label-smoothed distribution for the $n$-th target token over the molecular codebook $\mathcal{C}_{\mathcal{G}}$.

\begin{table*}[t]
\centering
\fontsize{8}{9}\selectfont
\setlength{\tabcolsep}{0.4mm}
\newcommand{\meanstd}[2]{$#1${\fontsize{7}{8}\selectfont$\mathord{\pm}#2$}}
\newcommand{\secondmeanstd}[2]{\underline{\meanstd{#1}{#2}}}
\newcommand{\bestmeanstd}[2]{{\boldmath$#1${\fontsize{7}{8}\selectfont$\mathord{\pm}#2$}}}

\begin{tabular}{@{}c l ccc ccc ccc@{}}
\toprule
\multirow{2}{*}{Class}
& \multirow{2}{*}{Method}
& \multicolumn{3}{c}{QM9S-IR}
& \multicolumn{3}{c}{QM9S-Raman}
& \multicolumn{3}{c}{FG26-IR} \\
\cmidrule(lr){3-5}
\cmidrule(lr){6-8}
\cmidrule(lr){9-11}
& & top-1 & top-3 & top-5
  & top-1 & top-3 & top-5
  & top-1 & top-3 & top-5 \\
\midrule

\multirow{2}{*}{RNN}
& MSNovelist
& \meanstd{29.59}{1.07}
& \meanstd{43.47}{1.63}
& \meanstd{53.07}{2.43}
& \meanstd{36.16}{1.85}
& \meanstd{53.01}{1.07}
& \meanstd{59.18}{3.04}
& \meanstd{28.22}{1.71}
& \meanstd{32.47}{1.48}
& \meanstd{39.84}{2.49} \\

& Spec2Mol
& \meanstd{33.63}{2.78}
& \meanstd{43.12}{3.90}
& \meanstd{50.01}{2.03}
& \meanstd{38.90}{3.21}
& \meanstd{51.61}{2.59}
& \meanstd{59.37}{2.24}
& \meanstd{28.92}{2.48}
& \meanstd{31.90}{2.41}
& \meanstd{34.28}{3.81} \\
\midrule

\multirow{2}{*}{Diff.}
& DiffMS
& \meanstd{12.93}{4.59}
& \meanstd{32.38}{5.33}
& \meanstd{53.63}{4.53}
& \meanstd{11.59}{5.07}
& \meanstd{33.60}{6.71}
& \meanstd{51.03}{5.00}
& \meanstd{14.20}{5.45}
& \meanstd{33.18}{5.26}
& \meanstd{46.63}{7.91} \\

& DiffSpectra
& \meanstd{40.24}{5.03}
& \meanstd{52.65}{7.59}
& \meanstd{60.98}{8.18}
& \meanstd{40.50}{4.11}
& \meanstd{51.55}{6.32}
& \meanstd{68.50}{7.54}
& \meanstd{28.60}{5.07}
& \meanstd{45.97}{5.55}
& \meanstd{50.35}{4.83} \\
\midrule

\multirow{6}{*}{Trans.}
& IBM
& \meanstd{49.87}{1.63}
& \meanstd{56.34}{1.12}
& \meanstd{62.21}{1.09}
& \meanstd{56.12}{0.79}
& \meanstd{71.23}{0.85}
& \meanstd{75.23}{1.21}
& \meanstd{37.46}{0.92}
& \meanstd{43.62}{1.24}
& \meanstd{47.74}{1.32} \\

& IR2Mol
& \meanstd{58.37}{1.96}
& \meanstd{72.13}{1.65}
& \meanstd{77.58}{2.52}
& \meanstd{63.05}{1.39}
& \meanstd{76.86}{2.97}
& \meanstd{79.32}{1.80}
& \meanstd{46.91}{1.07}
& \meanstd{53.79}{2.87}
& \meanstd{60.33}{1.71} \\

& PBSA-SELFIES
& \meanstd{47.00}{1.30}
& \meanstd{53.20}{1.55}
& \meanstd{54.78}{2.56}
& \meanstd{58.01}{0.64}
& \meanstd{59.62}{2.14}
& \meanstd{60.24}{1.42}
& \meanstd{35.28}{0.50}
& \meanstd{37.44}{2.23}
& \meanstd{38.55}{2.35} \\

& PBSA
& \secondmeanstd{67.43}{0.66}
& \secondmeanstd{82.06}{0.82}
& \secondmeanstd{83.57}{0.65}
& \meanstd{70.24}{0.63}
& \meanstd{84.09}{0.60}
& \meanstd{86.71}{0.49}
& \meanstd{46.74}{1.15}
& \meanstd{52.55}{1.29}
& \meanstd{58.75}{1.21} \\

& TranSpec
& \meanstd{63.43}{0.23}
& \meanstd{76.78}{0.30}
& \meanstd{81.23}{0.78}
& \secondmeanstd{72.87}{0.84}
& \secondmeanstd{85.20}{0.61}
& \secondmeanstd{87.83}{0.81}
& \secondmeanstd{50.68}{0.49}
& \secondmeanstd{59.63}{0.50}
& \secondmeanstd{64.16}{0.40} \\

& \textbf{CodeSpec}
& \bestmeanstd{76.10}{0.36}
& \bestmeanstd{85.97}{0.87}
& \bestmeanstd{88.15}{0.29}
& \bestmeanstd{80.71}{0.48}
& \bestmeanstd{88.23}{0.65}
& \bestmeanstd{89.64}{0.70}
& \bestmeanstd{55.22}{0.51}
& \bestmeanstd{66.75}{0.69}
& \bestmeanstd{70.32}{0.35} \\
\bottomrule
\end{tabular}

\caption{Performance comparison on the QM9S-IR, QM9S-Raman,
and FG26-IR datasets. Results are reported as mean
$\pm$ one standard deviation. The best and second-best mean results
are highlighted in \textbf{bold} and \underline{underlined},
respectively. The improvement of CodeSpec over the second-best baseline
is statistically significant under a paired \(t\)-test with \(p < 0.01\).}

\label{tab:performance_comparison}
\end{table*}

\begin{figure*}[t]
    \centering
    \includegraphics[width=\textwidth]{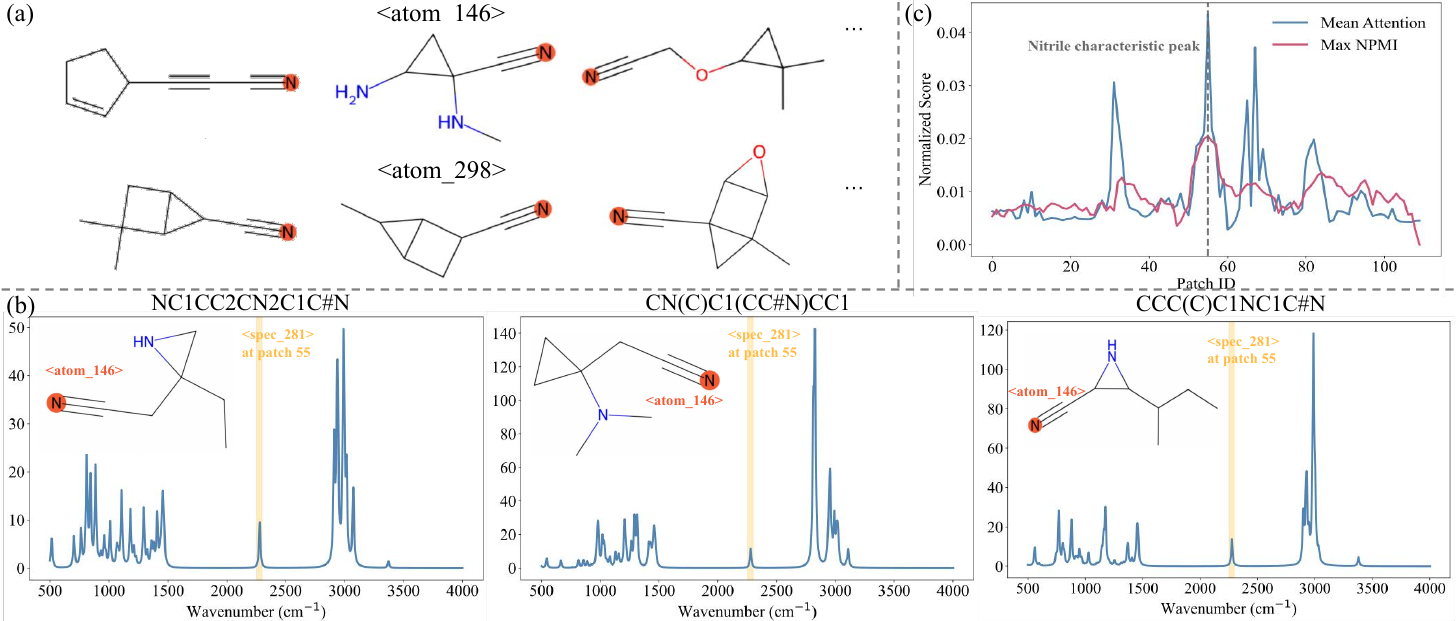}
    \caption{(a) Three molecules for nitrile-associated tokens \texttt{<atom\_146>} and \texttt{<atom\_298>}. (b) The strongest NPMI 0.352 between \texttt{<atom\_146>} and \texttt{<spec\_281>} at patch 55 corresponds to the nitrile characteristic peak. (c) Comparison between the mean attention weights and the maximum NPMI at each patch for \texttt{<atom\_146>}, $r=0.587$.}
    \label{fig:interp}
\end{figure*}

\subsection{Staged Training and Inference}
\label{subsec:training}

Prior to training the translator, the molecular and spectral tokenizers are optimized via $\mathcal{L}_{\mathcal{G}}$ and $\mathcal{L}_{\mathcal{S}}$, respectively. Being mutually independent and significantly more lightweight than the translator, these two stages incur minimal computational overhead and the two tokenizers can optionally be trained in parallel. Once converged (achieving >0.99 for both molecular reconstruction rate and spectral cosine similarity on the validation set), we cache the discrete token sequences on the training set to efficiently train the cross-modal translator with $\mathcal{L}_{\text{trans}}$.

At inference, given an unseen spectrum $\mathbf{s}$, we (i) run the spectral tokenizer to obtain $\mathbf{t}^{\mathcal{S}}$; (ii) autoregressively generate molecular tokens with beam search of width $B$, yielding the top-$k$ candidate sequences $\{\hat{\mathbf{t}}^{\mathcal{G}}_{(b)}\}_{b=1}^{k}$; and (iii) feed each candidate through the frozen molecular assembler to recover the corresponding 2D molecular graph $\hat{\mathcal{G}}_{(b)}=\mathrm{Dec}_{\mathcal{G}}\!\left(\hat{\mathbf{t}}^{\mathcal{G}}_{(b)}\right)$.
This design effectively decouples the generation process~\citep{meng2026cedar}: the translator predicts the necessary structural primitives, while the assembly of chemically valid graphs is delegated to the decoder of the molecular VQVAE, leveraging its pre-learned topological rules and strong generative capacity.

\section{Experiments}
\subsection{Experiment Setup}\label{sec:exp}

\noindent\textbf{Baselines:} We compare CodeSpec with MSNovelist~\cite{stravs2022msnovelist}, Spec2Mol~\cite{spec2mol_litsa2023end}, DiffMS~\cite{bohde2025diffms}, DiffSpectra~\cite{wang2025diffspectra}, IBM~\cite{ibm_alberts2024leveraging}, PBSA~\cite{pbsa_wu2025transformer}, IR2Mol~\cite{ir2mol_alberts2025setting}, and TranSpec~\cite{hu2025deep}.

\noindent\textbf{Datasets:} We conduct our experiments on two public datasets: QM9S~\cite{zou2023deep} and FG26~\cite{tao2026generation}. QM9S is partitioned into IR and Raman subsets. FG26 covers a broader range of heavy-atom types, providing a more chemically diverse benchmark.

\noindent\textbf{Implementation Details:} We evaluate with top-$k$ accuracy ($k \in \{1,3,5\}$)~\citep{wang2023setrank}. To encourage the model to learn intrinsic structure--spectrum relationships rather than dataset-specific biases, we augment both molecular representations and spectra during training. Following the original setting~\cite{zou2023deep}, we use a 90\%/5\%/5\% train/validation/test split, fixed across all stages to prevent data leakage. We optimize with AdamW~\cite{loshchilov2017decoupled} and train on NVIDIA RTX PRO 6000 GPUs.

\subsection{Performance Comparisons}
Table~\ref{tab:performance_comparison} compares CodeSpec with RNN-, diffusion-, and Transformer-based baselines on QM9S-IR, QM9S-Raman, and FG26-IR. We run every model three times and report the mean and one standard deviation. CodeSpec achieves the best mean performance across all nine dataset--metric combinations, improving top-1 accuracy over the second-best method by 12.86\%, 10.76\%, and 8.96\% on the three datasets, respectively.

The Transformer baselines generally outperform the RNN models, consistent with the advantage of self-attention in modeling long-range dependencies in molecular sequences. CodeSpec further surpasses Transformers that directly generate 1D SMILES or SELFIES, supporting the use of an environment-aware atom codebook as the generation target. Diffusion baselines incorporate useful 2D or 3D structural priors and model diverse molecular distributions through stochastic denoising. In our experiments, however, this strength does not translate into higher exact top-$k$ structure-recovery accuracy. Autoregressive sequence models instead use beam search to rank high-probability discrete token sequences. Overall, the results support decoupling structural representation learning from cross-modal translation: CodeSpec combines graph-derived structural priors with autoregressive Transformer generation.

\subsection{Interpretability Studies}

Interpretability plays a crucial role in structure elucidation. On the one hand, it facilitates the validation and even discovery of spectroscopic rules; on the other hand, establishing a reliable relationship between spectra and molecular substructures paves the way for advanced downstream chemical tasks, such as spectra-driven molecular discovery~\cite{green2022inverse}.

Our proposed CodeSpec inherently offers strong interpretability. Fundamentally, each peak in a vibrational spectrum corresponds to the energy difference of a normal mode transition for a specific molecular group within its local chemical environment~\cite{coates2000interpretation}. By design, our molecular tokens encapsulate an atom along with its functional group and local chemical environment, while the patch-wise spectral tokens capture the distinct spectral profiles within specific regions.

\begin{table}[!t]
    \centering
    \small
    \setlength{\tabcolsep}{5pt}
    \begin{tabular}{lcc}
        \toprule
        Token source & QM9S-IR & FG26-IR \\
        \midrule
        Stage 1 (molecular tokenizer) & 99.80 & 98.63 \\
        Stage 2 (spectral tokenizer) & 100.00 & 100.00 \\
        Stage 3 (translator) & 100.00 & 96.68 \\
        \bottomrule
    \end{tabular}
    \caption{Test-set codebook utilization (\%). Stage 3 counts molecular tokens in translator output.}
    \label{tab:codebook_utilization}
\end{table}

To validate CodeSpec's interpretability, we first identify a set of chemical functional-group roles $\Phi$ using SMARTS~\cite{daylight2019smarts} and designate a specific focal atom to represent each substructure. For each role $\phi\in\Phi$, we compute the conditional probability $P(\phi \mid t^\mathcal{G})$ and functional-group entropy to evaluate the purity of the molecular token $t^\mathcal{G}$. Second, to establish the association between molecular and spectral tokens, we compute the Normalized Pointwise Mutual Information (NPMI)~\cite{bouma2009normalized} between a given molecular token and all possible spectral tokens at each patch $m \in \{1,\dots,M\}$, constructing an NPMI matrix. In the matrix, a patch-wise spectral token with high NPMI is a strong condition for generating the molecular token. By further filtering for tokens that exhibit distinct peak-like vibrational modes, we can determine both the positions and the spectral profiles of the characteristic peaks for the functional group.

\noindent\textbf{Codebook Coverage and Token Specificity.}
Table~\ref{tab:codebook_utilization} reports codebook utilization on held-out data across the three stages. The 96.68--100\% utilization rules out gross codebook collapse and shows that the translator is not restricted to a small subset of molecular tokens. For the molecular tokens of two datasets, the average functional-group entropy is 0.082--0.096, indicating that most tokens have low-entropy functional-group distributions and typically correspond to a single group. Specifically, 59.0--60.7\% of the utilized tokens are group-specific (non-mixture), whereas 39.3--41.0\% are associated with multiple functional groups (mixture). Thus, CodeSpec combines broad vocabulary coverage with predominantly group-selective molecular tokens.

\noindent\textbf{Token--Spectrum Correspondence.}
We use the nitrile functional group as a case study, with its nitrogen atom as the focal atom. Within the validation set of QM9S-IR, this group appears 860 times. Our graph tokenizer encodes this group into two molecular tokens: \verb|<atom_146>| (823 occurrences) and \verb|<atom_298>| (37 occurrences). Meanwhile, the conditional probability $P(\phi \mid t^\mathcal{G})$ for the nitrile role is $100\%$ for both tokens. These two observations demonstrate a bidirectional exclusive correspondence. As illustrated in Figure~\ref{fig:interp}(a), \verb|<atom_298>| specifically represents a nitrile group attached to an aliphatic polycyclic system, while \verb|<atom_146>| captures a more generic nitrile environment. This confirms that our molecular tokenizer learns fine-grained, chemically meaningful local substructures.

We then examine the spectral associations of \verb|<atom_146>|. After evaluating its maximum NPMI in all $M$ patches (patch-maximum NPMI) and filtering for spectral tokens that physically represent absorption peaks, we identify patch 55 (with \verb|<spec_281>|) as the region with the highest statistical association. In our configuration, patch 55 maps to the 2260--2292\,cm$^{-1}$ region. This data-driven discovery aligns with established chemical domain knowledge, as the characteristic peak of the nitrile typically appears in 2240--2280\,cm$^{-1}$~\cite{coates2000interpretation} (Figure~\ref{fig:interp}(b)).

\noindent\textbf{Grounding Molecular-Token Generation.}
Having identified this token--spectrum correspondence, we investigate whether the translator utilizes it during generation via cross-attention. We extract the mean cross-attention weights at each patch when the model generates \verb|<atom_146>|. As shown in Figure~\ref{fig:interp}(c), the spatial distribution of attention weights exhibits a correlation with the patch-maximum NPMI (Spearman $r=0.587$). Notably, the attention scores reach a maximum at patch 55, coinciding with the region of highest NPMI and the nitrile absorption peak. This indicates that the model successfully directs its focus toward the characteristic region of the nitrile group. Beyond this positional correlation, we quantitatively assess the token-level alignment by computing the correlation between the attention scores for each patch-wise spectral token and the NPMI matrix, observing a strong Spearman correlation of 0.519.

Together, these results show that the learned correspondences between local molecular environments and spectral regions align with established spectroscopic rules and that the translator uses them to ground molecular-token generation in specific regions of the spectrum. To examine their generality, we repeat the analysis for primary-amine nitrogen, terminal-alkyne carbon, and the more complex amide-nitrogen environment. Across all four environments, the strongest associations recover established characteristic bands, and the NPMI and attention profiles correlate with Spearman $r>0.5$. Further experiments confirm that the translator relies on the identified characteristic bands when predicting the corresponding molecular tokens and that token-conditioned prototype spectra recover the corresponding vibrational signatures.

\subsection{Ablation Studies}
To assess the effectiveness of core components, we compare the complete model with the following variants: (1) \textit{SMILES}: employing SMILES as the translator target instead of molecular tokens; (2) \textit{w/o mol-token}: replacing the molecular tokenizer with a standard graph autoencoder that learns continuous graph-level latents; (3) \textit{w/o spec-token}: bypassing spectrum tokenization to feed continuous patch representations directly into the translator; (4) \textit{w/o DC}: removing differential-consistency reconstruction and adopting standard MSE as the spectrum reconstruction loss.

\begin{figure}[t]
    \centering
    \includegraphics[width=\columnwidth]{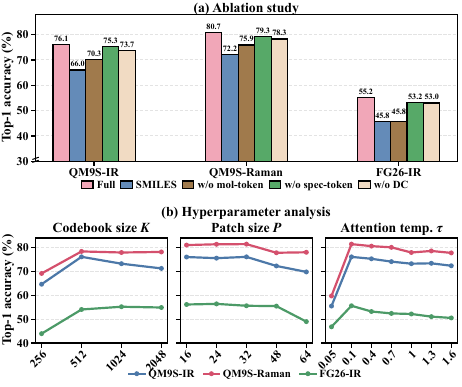}
    \caption{Ablation and hyperparameter analyses. (a) Top-1 accuracy of the full model and its variants. (b) Effects of codebook size, spectral patch size, and attention temperature.}
    \label{fig:ablation}
    \label{fig:hyperparameter}
\end{figure}

As illustrated in Figure~\ref{fig:ablation}(a), the largest degradations arise from the molecular-side variants. Molecular graph tokens substantially outperform convention-dependent 1D SMILES strings as the translation target. The \textit{w/o mol-token} result further suggests that the gain is not explained solely by self-supervised learning: autoregressively modeling discrete molecular graph tokens contributes substantially. Its larger degradation on FG26-IR may reflect the greater difficulty of learning continuous graph-level representations for the larger molecular graphs in FG26.

On the spectral side, the spectral tokenizer converts high-resolution continuous spectra into a compact vocabulary of recurring local patterns, providing a discrete bottleneck for cross-modal translation. More importantly, its primary role is to enable the token-level spectrum--structure association analyses above, rather than solely to improve predictive accuracy. Replacing differential-consistency reconstruction with standard MSE also reduces accuracy across all three datasets, supporting the value of preserving local peak morphology during spectral tokenization.

\subsection{Hyperparameter Analysis}
\label{subsec:hyperparameter}

Figure~\ref{fig:hyperparameter}(b) summarizes the effects of three key hyperparameters. \textbf{Codebook Size ($K = K_{\mathcal{G}} = K_{\mathcal{S}}$):} Small codebooks provide insufficient capacity for diverse atomic environments and local spectral patterns. Increasing $K$ initially improves accuracy, whereas larger codebooks can yield sparse token occurrences and make each cross-modal token mapping harder to estimate.
\textbf{Spectral Patch Size ($P$):} A patch size of 32 provides the best observed balance across the three datasets. Larger patches reduce sequence length but coarsen local spectral detail, while smaller patches preserve finer resolution at the cost of longer token sequences and greater computation.
\textbf{Attention Temperature ($\tau$):} Decreasing $\tau$ from 1.6 to 0.1 improves accuracy across all datasets by sharpening the cross-attention distribution. Reducing it further to 0.05 lowers performance, consistent with overly concentrated attention and more difficult optimization.

\section{Conclusion}

In this work, we introduced CodeSpec, a dual-codebook framework for \emph{de novo} molecular structure elucidation from vibrational spectra. By discretizing environment-aware atomic structures and local spectral patterns, CodeSpec combines graph-derived structural priors with autoregressive cross-modal translation. Experiments on QM9S and FG26 demonstrate consistent improvements in exact top-$k$ accuracy. Complementary analyses across diverse functional-group environments show that CodeSpec recovers associations between local molecular environments and diagnostic spectral regions that align with established spectroscopic rules, and that the translator relies on these chemically meaningful correspondences during molecular-token generation.

\section*{Acknowledgments}
This work was supported in part by New Generation Artificial Intelligence-National Science and Technology Major Project (Grant No. 2025ZD0122601), the National Natural Science Foundation of China (Grant No. 62506348), the Natural Science Foundation of Anhui Province (Grant No. 2508085QF211).

\bibliography{references}

\twocolumn[{%
  \centering\LARGE\bfseries Technical Appendix\par
  \vspace{16pt}
}]
\appendix

\section{Additional Implementation Details}\label{appendix:details}
The reported CodeSpec results use neither model ensembling nor chemical formulas as input. To compute top-$k$ accuracy, we convert predictions and ground-truth labels to canonical SMILES and perform exact string matching.

\subsection{Dataset Details of FG26}\label{appendix:dataset}

The FG26 dataset~\cite{tao2026generation} was developed by sampling molecular structures from two major databases, PubChem and ZINC22. Its construction began with the annotation of functional groups using RDKit's SMARTS-based pattern recognition, focusing on 26 representative groups that encompass the typical bonding configurations and elemental components prevalent in organic chemistry. 

\begin{figure*}[!t] 
    \centering
    \includegraphics[width=\textwidth]{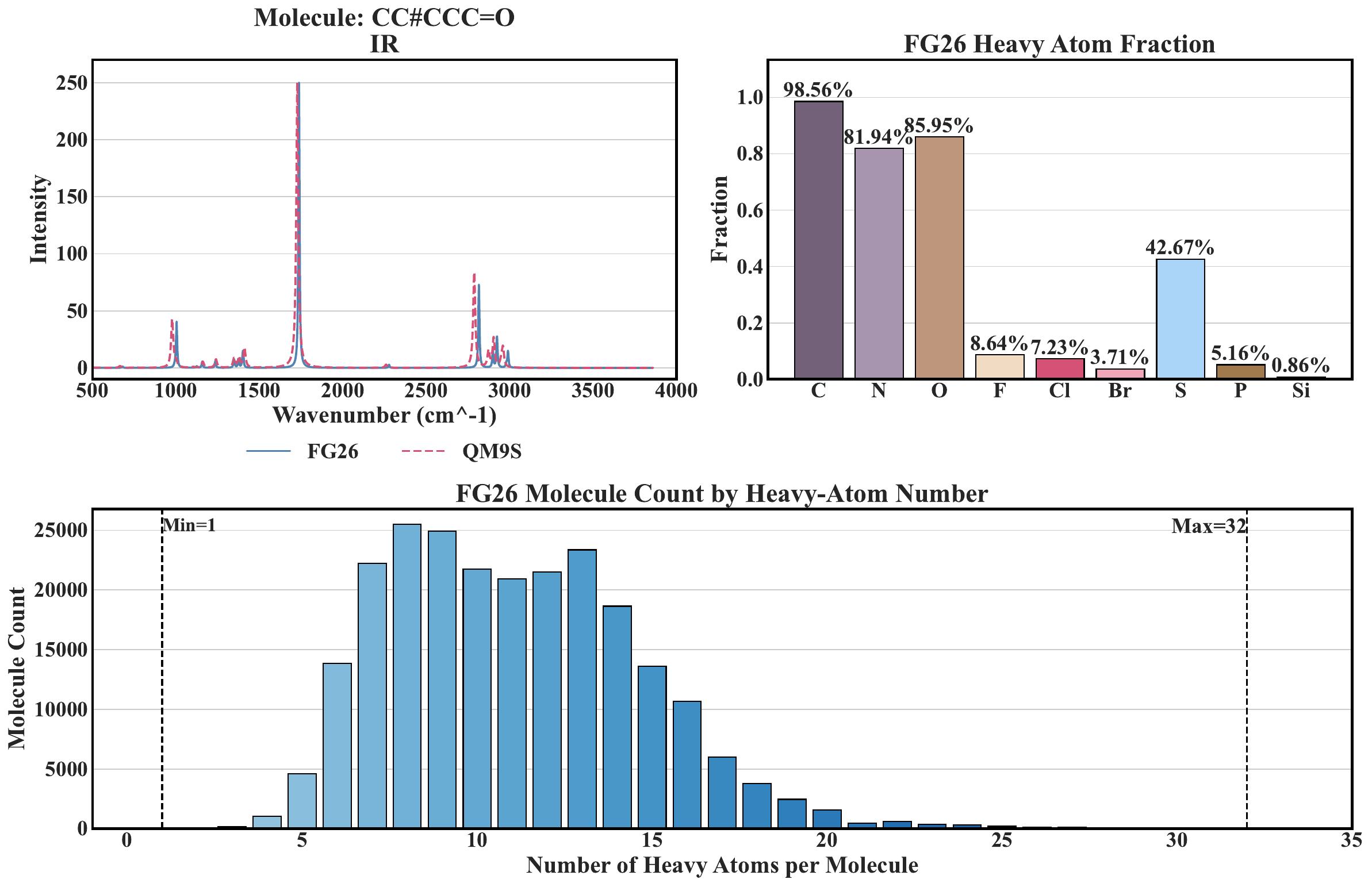} 
    \caption{Dataset characterization of FG26, including a representative IR spectrum (top left), element composition distribution (top right), and molecular size distribution by heavy atom count (bottom).} 
    \label{fig:placeholder} 
\end{figure*}

To ensure a balanced representation across these categories, a systematic sampling strategy was implemented to optimize the coverage of functional group combinations, supplemented by additional molecules for underrepresented groups. This process yielded a final library of 238,869 molecules. Compared with QM9S, FG26 contains molecules with more heavy atoms and therefore places greater demands on model generalization. As illustrated in Figure~\ref{fig:placeholder}, the dataset maintains a diverse yet controlled distribution of molecular sizes, with a concentration of molecules containing fewer than 32 heavy atoms. The elemental composition is restricted to C, H, O, N, S, F, Cl, P, Br, and Si, providing a representative cross-section of drug-like chemical space (see the elemental distribution in Figure~\ref{fig:placeholder}).

With the structural library finalized, the molecules were further characterized by spectra calculated via density functional theory (DFT). These raw quantum mechanical signatures were converted into fixed-length representations using Lorentzian broadening over predefined intervals. An example of the resulting digitized IR spectrum is provided in Figure~\ref{fig:placeholder}, showcasing the high-resolution features and modality-specific peaks that the model must interpret to resolve molecular structures. This transformation enables unified spectral modeling across diverse spectroscopic modalities while preserving the essential vibrational and electronic information.

\begin{table*}[t]
\centering
\small
\setlength{\tabcolsep}{7pt}
\begin{tabular}{l c c}
\toprule
\textbf{Statistic} & \textbf{QM9S} & \textbf{FG26} \\
\midrule
Number of Molecules       & 129,817 & 238,869 \\
Maximum Heavy Atom Count  & 9      & 32     \\
Number of Heavy Atom Types& 4      & 9      \\
Heavy Atom Types          & C, N, O, F & C, N, O, F, S, Cl, P, Br, Si \\
\bottomrule
\end{tabular}
\caption{Statistics of the QM9S and FG26 datasets.}
\label{tab:dataset_stats}
\end{table*}

\ifdefined\supplementarylayout
\newpage
\fi
\subsection{Hyperparameter Settings}\label{appendix:hyperparameter}
To ensure the reproducibility of our experiments, we provide a comprehensive summary of the hyperparameter settings in Table \ref{tab:hyperparams_t2spec}. The searched values are reported in the Hyperparameter Analysis; final settings were selected by jointly considering predictive performance, interpretability, and computational cost. The three runs use seeds 42, 43, and 44. The server ran Ubuntu 22.04 on Intel Xeon Platinum 8470Q CPUs, NVIDIA RTX PRO 6000 Blackwell GPUs, and 1\,TiB RAM.

\begin{table*}[t]
\centering
\small
\setlength{\tabcolsep}{7pt}
\begin{tabular}{l l c}
\toprule
\textbf{Component} & \textbf{Parameter} & \textbf{Value} \\
\midrule
\multirow{6}{*}{\makecell[l]{Molecular Graph \\ VQVAE}}
& Model Dimension ($d$) & 256 \\
& Encoder Layers & 6 \\
& Decoder Layers & 5 \\
& Codebook Size (QM9S/FG26) & 512 / 1024 \\
& Dropout & 0.1 \\
\midrule
\multirow{7}{*}{\makecell[l]{Spectrum \\ VQVAE}}
& Spectra Patch Length & 32 \\
& Spectra Model Dimension & 256 \\
& Attention Heads & 8 \\
& Encoder Layers & 6 \\
& Decoder Layers & 3 \\
& FFN Dimension & 1024 \\
& Dropout & 0.1 \\
\midrule
\multirow{5}{*}{\makecell[l]{Cross-Modal \\ Translation}}
& Transformer Dimension ($d$) & 448 \\
& FFN Dimension & 1792 \\
& Transformer Layers & 6 \\
& Attention Heads & 14 \\
& Dropout & 0.1 \\
\midrule
\multirow{5}{*}{\makecell[l]{Training \\ Hyperparameters}}
& Batch Size  & 1024 \\
& Learning Rate (Graph/Spectrum VQVAE) & $3\times10^{-4}$ / $1\times10^{-3}$ \\
& Learning Rate (Translator) & $6\times10^{-4}$ \\
& Label Smoothing & 0.12 \\
& Key Libraries & \makecell{PyTorch 2.7.0; NumPy 2.2.6;\\ RDKit 2026.3.1} \\
\bottomrule
\end{tabular}
\caption{Architectural and optimization hyperparameters.}
\label{tab:hyperparams_t2spec}
\end{table*}

\subsection{Data Augmentation Schemes}\label{appendix:data augmentation schemes}
To improve robustness and generalization, we apply distinct augmentation strategies to spectra and molecular-token sequences. Spectral augmentation perturbs signal intensities, whereas molecular augmentation presents equivalent token orderings of the same molecular graph.

\textbf{Spectral Augmentation} \quad During translator training, we apply a stochastic pointwise multiplicative perturbation. For an input spectrum $\mathbf{s}$, each element of the noise vector $\boldsymbol{\epsilon}$ is sampled independently from $\mathcal{U}(-0.15, 0.15)$. The augmented spectrum is

\begin{equation}
    \mathbf{s}' = \mathbf{s} \odot (1 + \boldsymbol{\epsilon}),
\end{equation}
where $\odot$ denotes elementwise multiplication. This operation perturbs local intensities while preserving peak positions and the nonnegativity of the spectrum.

\textbf{Molecular Augmentation} \quad An atom-level molecular-token sequence depends on the selected graph traversal: the same molecular graph can yield multiple equivalent token orderings determined by the DFS starting atom and branch-exploration order. SMILES augmentation likewise re-serializes the same graph rather than arbitrarily permuting characters; however, alternative SMILES strings can differ substantially because atom order, branch parentheses, ring-closure indices, and bond symbols may all change under the SMILES grammar. In contrast, our augmentation reorders the same set of atom-level molecular tokens according to alternative graph traversals. The token identities and underlying molecular topology remain unchanged; only the token order varies.

During Stage 1 and Stage 3 training, the data loader randomly samples one equivalent ordering for each molecule in every epoch. This exposes the molecular tokenizer and cross-modal translator to multiple orderings of the same graph, reducing their dependence on any particular traversal order.

Table~\ref{tab:atom-order} compares four atom orderings on QM9S-IR. Canonical order gives the highest reconstruction accuracy, but random depth-first search (DFS) gives the highest translation accuracy. In a separate test, we re-encoded each QM9S test molecule under 16 random DFS orderings. Exact graph recovery averaged 99.37\%, and 98.21\% of molecules decoded to the same graph under all 16 orderings.

\begin{center}
\small
\captionof{table}{Sensitivity to atom ordering on QM9S-IR (\%). Reconstruction measures exact graph recovery from encoded molecules. Top-$k$ measures structure recovery from spectra with beam width 8.}
\label{tab:atom-order}
\begin{tabular}{lrrrr}
\toprule
Ordering & Recon. & Top-1 & Top-3 & Top-5 \\
\midrule
Random DFS & 99.37 & 76.10 & 85.97 & 88.15 \\
Canonical & 99.81 & 57.84 & 71.98 & 76.65 \\
Random BFS & 99.26 & 74.96 & 85.21 & 86.89 \\
Random permutations & 89.41 & 54.48 & 57.41 & 58.89 \\
\bottomrule
\end{tabular}
\end{center}

\section{Baseline Details and Adaptations} \label{appendix:baseline}
To evaluate our method, we employ representative baselines for spectrum-driven molecular structure elucidation, covering recurrent, diffusion, and Transformer-based generators. MSNovelist~\cite{stravs2022msnovelist} and Spec2Mol~\cite{spec2mol_litsa2023end} use recurrent SMILES decoders with intermediate structural or latent-space conditioning. DiffMS~\cite{bohde2025diffms} uses a formula-constrained graph diffusion decoder for 2D molecular structure generation, whereas DiffSpectra~\cite{wang2025diffspectra} jointly predicts 2D topology and 3D geometry. IBM's model~\cite{ibm_alberts2024leveraging} introduces a Transformer for SMILES generation. PBSA~\cite{pbsa_wu2025transformer} and IR2Mol~\cite{ir2mol_alberts2025setting} further incorporate patch-based attention and optimize the translator architecture. In contrast to the patch-based strategy, TranSpec~\cite{hu2025deep} employs CNNs for feature extraction.

\textbf{Cross-modality adaptation.} For MS-based baselines, we replace modality-specific spectral inputs with vibrational-spectrum representations while retaining their molecular representations and generation paradigms. All adapted baselines are retrained and evaluated on the same IR or Raman splits and metrics as CodeSpec; molecular formulas, which are not always available in practice, are provided when required by the original method.

MSNovelist~\cite{stravs2022msnovelist} originally uses SIRIUS and CSI:FingerID to obtain a formula and probabilistic structural fingerprint from MS/MS, which condition a recurrent SMILES decoder. Since these fragmentation-derived quantities have no direct IR or Raman counterpart, we preserve the spectrum-conditioning-to-recurrent-generation design but replace its MS-only front end with a 1D CNN over normalized vibrational intensities. An attention-augmented GRU performs character-level SMILES generation, followed by canonicalization and validity filtering; SMILES augmentation is used during training.

Spec2Mol~\cite{spec2mol_litsa2023end} maps spectra into the chemical latent space of a separately pre-trained GRU SMILES autoencoder. Its original 1D CNN receives four MS/MS channels tied to precursor-ion and collision-energy settings. We replace these MS-specific channels with one continuous IR or Raman sequence while retaining its two-stage design: the GRU autoencoder defines the molecular space, and the 1D CNN spectrum encoder is aligned with that space before the pre-trained decoder generates SMILES. Thus, the input representation changes, but the latent-alignment objective and molecular generator do not.

DiffMS~\cite{bohde2025diffms} originally uses a formula Transformer to encode MS peaks, their assigned formulas, and neutral losses. We replace this MS-specific spectral representation with patch embeddings of the continuous IR or Raman signal while retaining a Transformer spectral encoder. Its formula-constrained discrete graph diffusion decoder and fingerprint--structure pretraining are kept unchanged. We update the dataset-specific atom vocabulary and graph statistics and provide the ground-truth molecular formula required by the model.

DiffSpectra~\cite{wang2025diffspectra}: infers 2D topology and 3D geometry of molecules from multi-modal spectra using an SE(3)-equivariant diffusion model, with a SpecFormer encoder for spectral representation and a Diffusion Molecule Transformer denoiser. We provided the model with chemical formulas as additional input, as the diffusion-based method requires this information.

\begin{figure*}[!t]
    \centering
    \includegraphics[width=\textwidth]{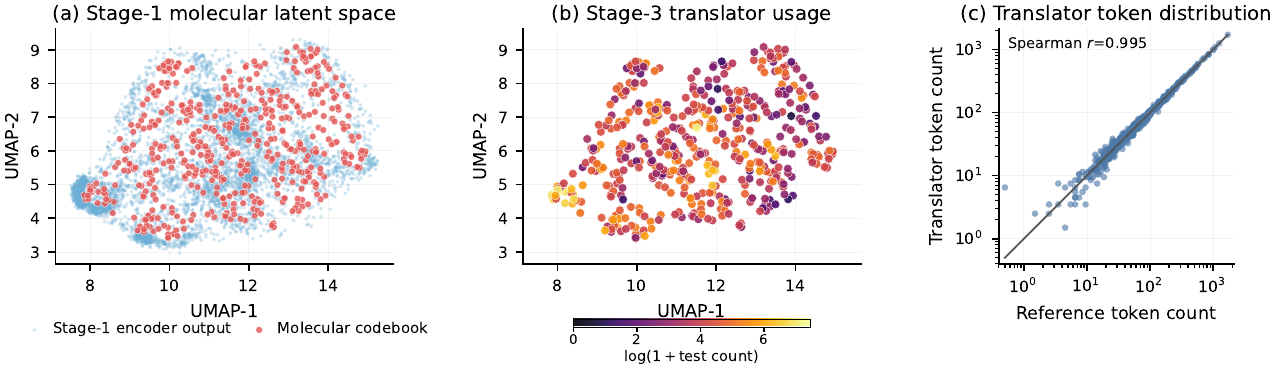}
    \caption{Held-out QM9S-IR representation and translator diagnostics. (a) UMAP fitted on the molecular codebook embeddings, with test-set Stage-1 molecular-encoder outputs projected by the same fitted transform. (b) Stage-3 translator usage, where the continuous heatmap color scale encodes $\log(1+\mathrm{count})$ on the test set. The molecular codebook has identical coordinates in panels (a) and (b). (c) Marginal counts of molecular codes in reference test tokens and translator outputs; the gray line denotes equality.}
    \label{fig:codebook_diagnostics}
\end{figure*}

IBM~\cite{ibm_alberts2024leveraging}: establishes a sequence-to-sequence Transformer architecture that takes the molecular formula and infrared (IR) spectrum as inputs to directly predict the complete molecular structure in the form of SMILES strings.

IR2Mol~\cite{ir2mol_alberts2025setting}: improves a patch-based Transformer with post-layer normalization and pseudo-experimental spectra augmentation to enable more accurate molecular structure prediction from infrared spectra.

PBSA~\cite{pbsa_wu2025transformer}: develops a patch-based Transformer with adaptive peak-only noise augmentation to better preserve spectral semantics, further advancing structure elucidation from infrared spectra.

TranSpec~\cite{hu2025deep}: adopts a Transformer-based encoder--decoder architecture for spectrum-to-structure translation, utilizes CNNs or MLPs for spectral feature extraction rather than patch-based encoding, and integrates a graph neural network (SpecGNN) to reorder candidate SMILES strings by spectral similarity for enhanced prediction accuracy. We opt for the CNN version because it achieves better performance in general.

On QM9S-IR, TranSpec, PBSA, and CodeSpec have 45.35M, 47.31M, and 52.19M parameters, respectively. At batch size 32 and beam width 8, mean end-to-end inference time per batch was 433\,ms for TranSpec, 189\,ms for PBSA, and 149\,ms for CodeSpec.

We also retrained CodeSpec and PBSA on a structure-based split of QM9S-IR. We grouped 129,817 molecules into 451 clusters using maximum common edge subgraph (MCES) distance, requiring each molecule to lie within distance $<7$ of its cluster center. Assigning whole clusters to the training, validation, and test sets yielded 116,835, 6,490, and 6,492 molecules, respectively. Top-1/3/5 accuracy was 74.14/81.82/84.32\% for CodeSpec and 62.15/75.82/81.19\% for PBSA.

\ifdefined\supplementarylayout
\newpage
\fi
\section{Codebook and Decoding Statistics}
\label{appendix:codebook-decoder-diagnostics}

We analyze the complete 6,492-molecule QM9S-IR test split. We first fit UMAP only on the 512 learned molecular codebook embeddings, then apply the fitted transform to a fixed reservoir sample of 5,000 test-set Stage-1 molecular-encoder outputs in the vector-quantizer input space. Figure~\ref{fig:codebook_diagnostics}(a) overlays these transformed encoder outputs and the codebook embeddings. Figure~\ref{fig:codebook_diagnostics}(b) reuses exactly the same codebook coordinates, with a continuous heatmap color scale encoding $\log(1+\mathrm{count})$ for each code in the Stage-3 translator outputs, while panel (c) directly compares reference-token and translator-output counts. The reference tokens use 511/512 molecular codes (normalized perplexity 0.538), whereas the translator outputs use all 512 codes (normalized perplexity 0.537).

\begin{center}
    \centering
    \small
    \setlength{\tabcolsep}{8pt}
    \begin{tabular}{lccc}
        \toprule
        Token source & Valid & Exact & Unique \\
        \midrule
        Stage 1 & 99.98 & 99.42 & 100.00 \\
        Stage 3 & 96.40 & 76.10 & 99.57 \\
        \bottomrule
    \end{tabular}
    \captionof{table}{Frozen-assembler diagnostics on QM9S-IR test molecules (\%). Stage 1 uses deterministic canonical molecular tokens, whereas Stage 3 uses the primary sequence returned by fixed eight-beam decoding. Valid means full RDKit sanitization, and uniqueness is computed among valid canonical structures.}
    \label{tab:assembler_diagnostics}
\end{center}

The translator exercises all 512 molecular codes, and its test marginal closely matches the reference-token distribution (Spearman $r=0.9949$; Jensen--Shannon divergence $0.00093$ bits; Figure~\ref{fig:codebook_diagnostics}(c)). Accordingly, no appreciable distributional shift is observed between Stage 1 and Stage 3 at the marginal token level. From Stage 1 to Stage 3, exact graph accuracy decreases by 23.32 percentage points, whereas validity decreases by 3.58 points. Thus, most Stage 3 outputs remain chemically valid even when translation errors lead to incorrect molecular topologies.

\begin{figure*}[!t]
    \centering
    \includegraphics[width=\textwidth]{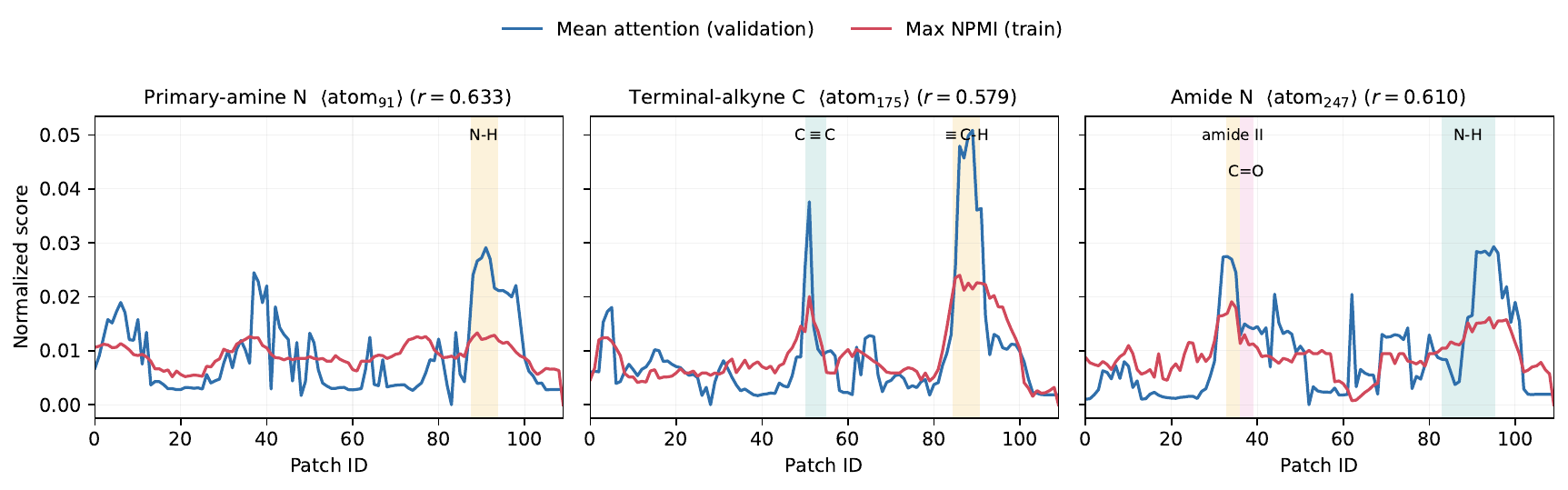}
    \caption{Additional token-to-spectrum alignments. Patch-maximum NPMI is estimated on the training set and event-weighted mean cross-attention on the validation set. Shaded regions denote the characteristic primary-amine N--H, terminal-alkyne C$\equiv$C/C--H, and amide-II/C=O/N--H bands.}
    \label{fig:additional_interpretability}
\end{figure*}

To test molecular quantization at fixed atom-level granularity, we replaced the molecular VQ-VAE with a continuous atom-level autoencoder and trained the translator to predict its latent vectors with mean squared error. QM9S-IR top-1 accuracy was 56.19\% with continuous targets and 76.10\% with discrete targets.

\section{Structure Elucidation on Experimental Spectra}
\label{appendix:experimental-multispectral}

We further evaluate structure elucidation using experimental spectra from the SDBS dataset\ifdefined\supplementarylayout~\cite{wu2025multimodal}\fi. We use both IR and Raman spectra, provide the molecular formula as an auxiliary input, and split the SDBS molecules into 85\%/10\%/5\% training, validation, and test sets. Because experimental spectra are scarce, we first resample and normalize FG26-IR and FG26-Raman onto the corresponding modality-specific axes of the SDBS spectra, pretrain the models on the simulated FG26 spectra, and then perform domain-adaptation fine-tuning on the experimental training split. For Multimodal TranSpec\ifdefined\supplementarylayout~\cite{wu2025multimodal}\fi, we retain its modality-specific feature extraction and multimodal fusion pipeline. For PBSA~\cite{pbsa_wu2025transformer} and CodeSpec, we adopt a simple yet effective fusion strategy: the IR and Raman spectra are mapped through separate embedding layers with modality-type encodings, and the resulting representations are concatenated.

\begin{center}
    \centering
    \small
    \setlength{\tabcolsep}{8pt}
    \begin{tabular}{lccc}
        \toprule
        Method & top-1 & top-3 & top-5 \\
        \midrule
        TranSpec & 41.8 & 46.2 & 53.5 \\
        PBSA & 35.7 & 44.3 & 47.1 \\
        CodeSpec & \textbf{47.3} & \textbf{53.4} & \textbf{56.2} \\
        \bottomrule
    \end{tabular}
    \captionof{table}{Exact structure-recovery accuracy on the paired experimental SDBS test split (\%).}
    \label{tab:experimental-multispectral}
\end{center}

CodeSpec improves over the second-best method by 5.5, 7.2, and 2.7 percentage points at top-1, top-3, and top-5, respectively; the top-1 gain corresponds to a 13.2\% relative improvement. The ranking is consistent with the simulated-spectrum benchmarks, indicating that CodeSpec's performance advantage extends to this experimental multimodal setting.

\section{Details of Interpretability Studies}

\subsection{Normalized Pointwise Mutual Information}

Normalized Pointwise Mutual Information (NPMI) measures the association between two events by normalizing Pointwise Mutual Information (PMI) to a fixed range. NPMI is zero under independence, is positive when events co-occur more often than expected, and approaches $-1$ as their joint probability approaches zero; a value of $1$ indicates perfect co-occurrence. The normalization makes associations more comparable across token pairs with different frequencies.

For a target molecular token $t^\mathcal G$ and a spectral token $t^\mathcal S_m$ at position $m$, we compute
\begin{equation}
\text{NPMI}(t^\mathcal G, t^\mathcal S_m) = \frac{\text{PMI}(t^\mathcal G, t^\mathcal S_m)}{-\ln P(t^\mathcal G, t^\mathcal S_m)} = \frac{\ln\left(\frac{P(t^\mathcal G, t^\mathcal S_m)}{P(t^\mathcal G)P(t^\mathcal S_m)}\right)}{-\ln P(t^\mathcal G, t^\mathcal S_m)},
\end{equation}
where $P(t^\mathcal G)$ is the marginal probability of the target molecular token being present in a sample, $P(t^\mathcal S_m)$ is the marginal probability of the spectral token occurring specifically at sequence position $m$, and $P(t^\mathcal G, t^\mathcal S_m)$ denotes their joint co-occurrence probability. Empirically, these terms are calculated as the fraction of the $N$ samples in the split used to estimate NPMI in which the respective tokens appear.

\begin{figure*}[!t]
    \centering
    \includegraphics[width=\textwidth]{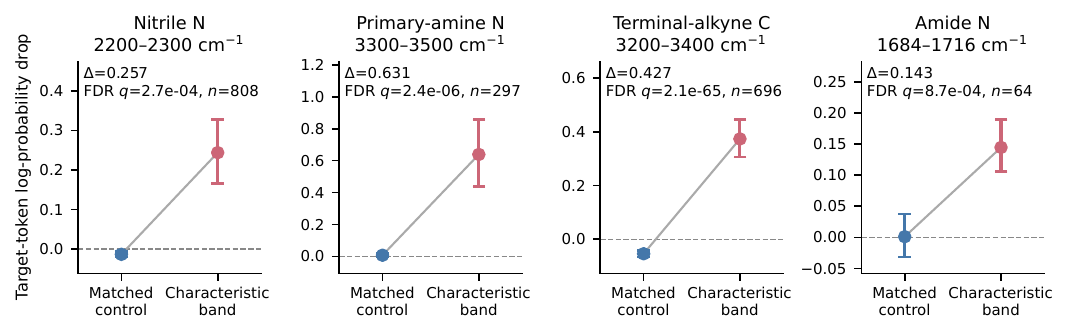}
    \caption{Energy-matched band perturbation on held-out QM9S-IR spectra. Points and whiskers show mean target-token log-probability drops and 95\% bootstrap confidence intervals. Each matched-control observation averages three off-band controls scaled per spectrum to match the peak energy removed from the target band exactly; $\Delta$ is the paired target-minus-control mean and $q$ is the one-sided Wilcoxon result after FDR correction across the four cases. The reported $n$ is the number of token-positive spectra for which three matched controls exist.}
    \label{fig:band_specific_reliance}
\end{figure*}

\subsection{Codebook Utilization and Functional-Group Entropy}

Following the token-level analysis of AtomDisc\ifdefined\supplementarylayout~\cite{zhang2025atomdisc}\fi, Stage-1 molecular utilization is the fraction of the $K_{\mathcal G}$ code indices that occur at least once in the ground-truth test sequences $\mathbf{t}^{\mathcal G}$, and Stage-2 spectral utilization is the corresponding fraction of the $K_{\mathcal S}$ indices observed in the test-spectrum sequences $\mathbf{t}^{\mathcal S}$. Stage 3 uses the same $K_{\mathcal G}$ denominator and counts molecular-token indices in the top-ranked predicted $\mathbf{t}^{\mathcal G}$ sequence under the same eight-beam decoding used for evaluation. PAD, EOS, and other special symbols are excluded.

For molecular-token specificity, let $\Phi=\{\phi_1,\ldots,\phi_{34}\}$ denote the set of SMARTS-defined functional-group focal-atom roles. Atoms matching more than one role are excluded. For each $\phi\in\Phi$, we estimate $P(\phi\mid t^{\mathcal G})$ as the fraction of test focal atoms assigned token $t^{\mathcal G}$ that have role $\phi$. The normalized functional-group entropy is
\begin{equation}
-\frac{\sum_{\phi\in\Phi} P(\phi\mid t^{\mathcal G})
\log P(\phi\mid t^{\mathcal G})}{\log|\Phi|}.
\end{equation}
We report its unweighted mean over utilized molecular tokens with at least one focal-role assignment. Following AtomDisc's 0.1 threshold, $t^{\mathcal G}$ is a mixture token if at least two roles $\phi\in\Phi$ satisfy $P(\phi\mid t^{\mathcal G})>0.1$; otherwise it is non-mixture. The mixture and non-mixture ratios use this functional-group-associated token set as their denominator.

\subsection{Additional Functional-Group Cases}
\label{appendix:additional-interpretability-cases}

We repeat the molecular-token, spectral-token, and cross-attention analysis for three additional atom roles on QM9S-IR. To separate discovery from evaluation, token--spectral-token NPMI is estimated on the training set, cross-attention is measured on the validation set, and token purity and coverage are evaluated on the test set.

\begin{center}
    \centering
    \small
    \setlength{\tabcolsep}{3pt}
    \begin{tabular}{lcccc}
        \toprule
        Atom role & P./C. & Band (cm$^{-1}$) & NPMI & $r$ \\
        \midrule
        Primary-amine N & 1.000/0.927 & 3348--3380 & 0.436 & 0.633 \\
        Terminal-alkyne C & 1.000/1.000 & 3252--3284 & 0.798 & 0.579 \\
        Amide N & 0.826/0.937 & 1588--1620 & 0.613 & 0.610 \\
        \bottomrule
    \end{tabular}
    \captionof{table}{Additional interpretability cases. Purity and coverage (P./C.) are measured on the test set. The listed band is the strongest chemically matched training-set NPMI region; $r$ is the Spearman correlation between the patch-maximum training NPMI and event-weighted mean validation attention profiles.}
    \label{tab:additional_interpretability}
\end{center}

\textbf{Primary-amine nitrogen.}
Four molecular codes represent primary-amine nitrogen with test purity 1.000 and coverage 0.927. For the dominant code \verb|<atom_91>|, all 328 test occurrences are primary-amine nitrogens. Its strongest training-set association is \verb|<spec_151>| at patch 89 (3348--3380\,cm$^{-1}$; NPMI 0.436), within the characteristic N--H stretching region. The validation attention profile follows the independently estimated NPMI profile with Spearman $r=0.633$ (Figure~\ref{fig:additional_interpretability}).

\textbf{Terminal-alkyne carbon.}
The learned code \verb|<atom_175>| has a bidirectional correspondence with terminal-alkyne carbon: all 737 test occurrences of this code are terminal alkyne carbons, and all 737 such atoms receive this code. Its strongest association, \verb|<spec_786>| at patch 86 (3252--3284\,cm$^{-1}$; NPMI 0.798), recovers the terminal $\equiv$C--H stretch. A second association at 2164--2196\,cm$^{-1}$ (NPMI 0.516) recovers the C$\equiv$C stretch. Cross-attention peaks in the same terminal C--H region, and the attention and NPMI profiles have Spearman $r=0.579$.

\textbf{Amide nitrogen.}
The more heterogeneous amide-N role is represented by three molecular codes with test purity 0.826 and coverage 0.937. For the dominant code \verb|<atom_247>|, its strongest matched association is \verb|<spec_271>| at patch 34 (1588--1620\,cm$^{-1}$; NPMI 0.613), in the coupled amide-II N--H-bending/C--N-stretching region. Further associations recover C=O at 1684--1716\,cm$^{-1}$ (NPMI 0.417) and N--H stretching at 3508--3540\,cm$^{-1}$ (NPMI 0.519). The validation attention and training NPMI profiles are positively correlated ($r=0.610$), extending the analysis beyond simple functional-group environments.

\begin{figure*}[!t]
    \centering
    \includegraphics[width=\textwidth]{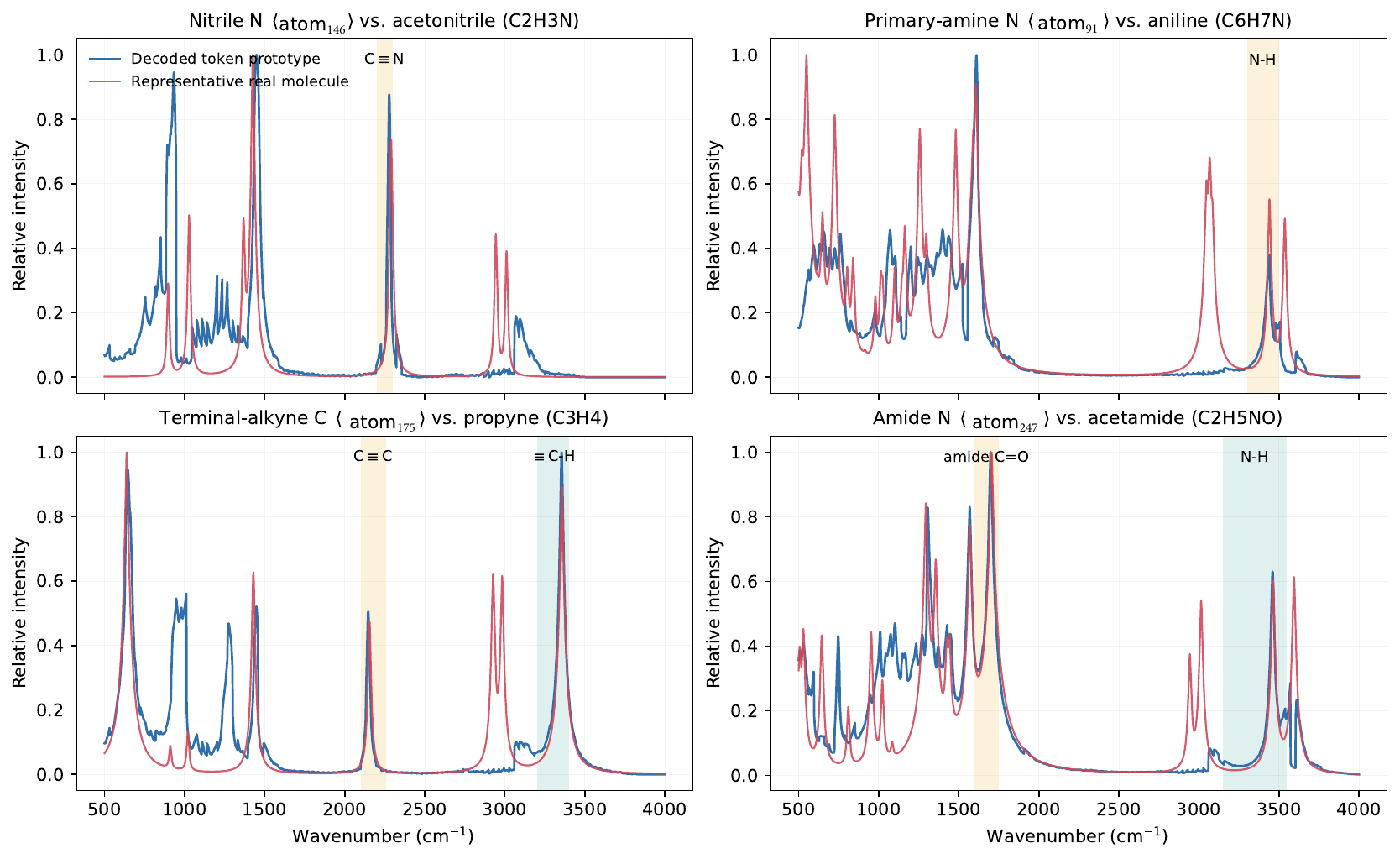}
    \caption{Token-conditioned prototype spectra and representative real-molecule references. Each spectrum is independently scaled to unit maximum; shaded regions mark the expected characteristic bands.}
    \label{fig:prototype_spectra}
\end{figure*}

\subsection{Band-Specific Reliance with Energy-Matched Controls}
\label{appendix:band-specific-reliance}

The preceding NPMI and attention analyses establish association and model focus; this experiment asks whether target-token prediction depends specifically on the identified characteristic band rather than being generically sensitive to spectral signal removal. Keeping the translator frozen, we evaluate held-out QM9S-IR test spectra containing the target molecular token. For each spectrum, we attenuate the peak residual within the characteristic band and measure the teacher-forced log-probability drop of the target token. We apply the same perturbation to three off-band control regions selected without consulting model outputs, scaling each control to remove exactly the same peak energy. We define $\Delta$ as the target-band drop minus the mean matched-control drop; therefore, $\Delta>0$ indicates band-location-specific reliance.

Figure~\ref{fig:band_specific_reliance} shows mean target-minus-control drops of 0.257, 0.631, 0.427, and 0.143 for nitrile N, primary-amine N, terminal-alkyne C, and amide N, respectively; the corresponding target tokens are \verb|<atom_146>|, \verb|<atom_91>|, \verb|<atom_175>|, and \verb|<atom_247>|. All four paired effects remain significant after FDR correction ($q<9\times10^{-4}$).

\subsection{Prototype Spectra Decoded from Molecular Tokens}
\label{appendix:prototype-spectra}

To visualize the spectral pattern represented by a molecular token, we construct a conditional prototype spectrum. For each target molecular token, we take the spectral token with maximum NPMI at every patch, and pass it through the frozen Stage-2 spectrum decoder to generate the prototype spectrum for the given target molecular token. We compare each prototype with a representative molecule chosen a priori from the same dataset based on chemical simplicity and familiarity: acetonitrile for a nitrile, aniline for a primary amine, propyne for a terminal alkyne, and acetamide for an amide.

Figure~\ref{fig:prototype_spectra} compares four decoded prototypes with their representative molecules. The simple cases recover C$\equiv$N at 2278 versus 2290\,cm$^{-1}$, N--H at 3441 versus 3441\,cm$^{-1}$, and C$\equiv$C/$\equiv$C--H at 2147/3355 versus 2155/3357\,cm$^{-1}$. More importantly, the amide-N prototype recovers two coupled signatures of the larger amide moiety: C=O at 1699 versus 1705\,cm$^{-1}$ and N--H at 3460 versus 3463\,cm$^{-1}$. The four full-spectrum Spearman correlations are 0.666, 0.871, 0.774, and 0.823, respectively. Remaining differences mainly reflect other groups in the representative molecules, whereas the prototype isolates the spectral pattern encoded by the selected token. This makes the discrete vocabulary chemically inspectable and may support token-level model auditing, substructure-based spectrum retrieval, and interpretation of unknown compounds.

\end{document}